\pdfoutput=1
\documentclass[conference,letterpaper]{IEEEtran}

\usepackage[utf8]{inputenc}
\usepackage[T1]{fontenc}
\usepackage{url}
\usepackage{ifthen}
\usepackage{cite}
\usepackage[cmex10]{amsmath}
\usepackage{amssymb}
\usepackage{bm}
\usepackage{tikz}
\usetikzlibrary{arrows.meta,decorations.pathreplacing}

\newtheorem{theorem}{Theorem}
\newtheorem{lemma}{Lemma}
\newtheorem{corollary}{Corollary}

\newcommand{\E}{\mathbb{E}}
\newcommand{\Prb}{\Pr}
\newcommand{\Var}{\operatorname{Var}}
\newcommand{\supp}{\operatorname{supp}}
\newcommand{\Bern}{\mathrm{Bern}}
\newcommand{\Bin}{\mathrm{Bin}}
\newcommand{\Geom}{\mathrm{Geom}_0}
\newcommand{\NegBin}{\mathrm{NegBin}}
\newcommand{\Unif}{\mathrm{Unif}}
\newcommand{\Del}{\mathrm{Del}}
\newcommand{\BSC}{\mathrm{BSC}}
\newcommand{\id}{\mathrm{id}}
\newcommand{\nats}{\mathrm{nats}}
\newcommand{\KL}{\mathrm{KL}_{\nats}}
\newcommand{\Dnats}{D_2^{\nats}}
\newcommand{\Hnats}{H_{\nats}}
\newcommand{\Inats}{I_{\nats}}
\newcommand{\hnats}{h_{\nats}}
\newcommand{\Ichi}{I_{\chi^2}}
\newcommand{\Cunif}{\mathcal{C}_{\mathrm{unif}}}
\newcommand{\Rjp}{\overline{R}_{\mathrm{JP}}}
\newcommand{\Rcoll}{\overline{R}_{\mathrm{coll}}}
\newcommand{\hgrid}{h_{\mathrm{grid}}}
\newcommand{\Emask}{\mathcal{E}_{\mathrm{mask}}}
\newcommand{\Npos}{N_{\mathrm{pos}}}
\newcommand{\Yout}{Y_{\mathrm{out}}}
\newcommand{\ind}{\mathbf{1}}

\begin{document}

\title{Cubic Information Rates for I.I.D.\ Inputs at High Deletion Probabilities}

\author{%
  \IEEEauthorblockN{Bowen Sun}
  \IEEEauthorblockA{Department of Electrical and Computer Engineering\\
                    Johns Hopkins University\\
                    Baltimore, MD, USA\\
                    Email: bsun39@jh.edu}}

\maketitle

\begin{abstract}
With retention probability $a \in (0,1)$, we prove that the mutual information
rate of fair i.i.d.\ binary inputs over the binary deletion channel $\Del_{1-a}$
is $\Theta(a^3)$ nats per input bit as $a \downarrow 0$. Combining a shifted
coarse-block test via the Donsker--Varadhan variational formula with a quantized
starting-grid boundary argument (at most $\ln(8e)$ nats per segment, independent
of $a$) yields an elementary lower bound $\Cunif(1-a) \ge a^3/(2\times 10^6)$,
recovering positivity $\Cunif(\rho) > 0$ for all $\rho \in [0,1)$ without
spin-glass machinery and sharpening Jeong and Pernice's $\Omega(a^{362})$ lower
bound to the optimal order. Together with our self-contained upper bound
$\Rjp(a) = a^3/4 + O(a^4)$, this determines the exact asymptotic order of the
nontrivial excess $f_{\mathrm{pl}}(a) - f_{\mathrm{null}}^{\mathrm{ann}}(a)
= \Cunif(1-a)$ in their \S5.3 open problem. The same proof establishes
$R(P_X, W; 1-a) = \Theta_{P_X,W}(a^3)$ for every fixed nondegenerate
finite-alphabet i.i.d.\ input $P_X$ and discrete memoryless channel $W$ (with a
uniform two-parameter bound $\Theta((1-2\delta)^4 a^3)$ for
$\BSC_\delta \circ \Del_{1-a}$), while a $\chi^2$ collision second-moment bound
proves that \emph{every} i.i.d.\ binary input $\Bern(p)$ ($p \in [0,1]$) obeys
$R(\Bern(p), \id; 1-a) \le \Rjp(a) = a^3/4 + O(a^4)$.
\end{abstract}

\section{Introduction and Related Work}

The binary deletion channel $\Del_\rho$ independently deletes each bit with
probability $\rho \in (0,1)$ and retains it with probability $a := 1 - \rho$,
preserving the relative order of retained bits without revealing their
positions. By Dobrushin's coding theorem~\cite{dobrushin1967}, the mutual
information rate
$\Cunif(\rho) := \lim_{n\to\infty} \frac{1}{n}\Inats(X^n; \Del_\rho(X^n))$
for fair i.i.d.\ binary inputs $X^n \sim \Bern(1/2)^{\otimes n}$ equals the
maximum rate of uniformly random codebooks; see~\cite{mitzenmacher2009} for a
survey, and~\cite{holden2019} for the closely related random-string trace
reconstruction problem under arbitrary deletion probability.

At low deletion rates ($\rho \to 0$), Gallager~\cite{gallager1961},
Zigangirov~\cite{zigangirov1969}, and Diggavi and
Grossglauser~\cite{diggavi2006} established the uniform-input lower bound
$(1 - h_2(\rho))\ind_{\{\rho \le 1/2\}}$ bits, matched to leading order
$C(\rho) \le 1 - (1-o(1))h_2(\rho)$ bits by Kalai, Mitzenmacher, and
Sudan~\cite{kalai2010}; Kanoria and Montanari~\cite{kanoria2013} derived the
expansion $C(\rho) = 1 + \rho\log_2\rho - A_1\rho + A_2\rho^2 + O(\rho^{3-\epsilon})$
bits, showing that fair i.i.d.\ inputs are first-order optimal as $\rho \to 0$.
At high deletion rates ($a = 1-\rho \downarrow 0$), however, the classical
lower bound vanishes for $\rho \ge 1/2$, whereas correlated run-length/Markov
inputs achieve linear capacity $C(1-a) = \Theta(a)$: lower bounds of $0.1185a$
bits~\cite{mitzenmacher2006} (further developed in~\cite{drinea2007,kirsch2010})
and linear upper bounds~\cite{fertonani2010,dalai2011,rahmati2015,cheraghchi2019}
have been tightened by Rubinstein and Con~\cite{rubinstein2023} to $0.1221a$
and $0.3745a$ bits ($\rho \ge 0.68$), respectively.

For \emph{i.i.d.\ inputs} as $a \downarrow 0$, Drmota, Szpankowski, and
Viswanathan~\cite[Thm.~3]{drmota2012} established the sublinear upper bound
$R(\Bern(p), \id; 1-a) = O(a^{4/3}\log(1/a))$ for biased and uniform inputs.
Han, Ordentlich, and Shayevitz~\cite{han2016} improved numerical upper bounds on
$\Cunif$ over a range of $\rho$ via adjacency events. Pernice, Isik, and
Weissman~\cite{pernice2024} gave efficiently computable numerical upper bounds
and conjectured $\Cunif(\rho) > 0$ for all $\rho \in [0,1)$. Jeong and
Pernice~\cite{jeong2026} recently settled this conjecture via spin-glass
quenched free energies of the Random Subsequence Model (Corollary~1.2),
obtaining an explicit lower bound $\Omega(a^{362})$ (Theorem~3.13) and an exact
annealed free-energy upper bound $\Rjp(a)$ (Theorem~1.3), linked to
$\Cunif(1-a)$ via~\cite[Eq.~(1.3)]{jeong2026}:
\begin{equation}
  f_{\mathrm{pl}}(a) - \big[\hnats(a) - a\ln 2\big] = \Cunif(1-a).
  \label{eq:jp_link}
\end{equation}
Since the null annealed baseline
$f_{\mathrm{null}}^{\mathrm{ann}}(a) := \hnats(a) - a\ln 2 \sim a\ln(1/a)$
already fixes the leading order of $f_{\mathrm{pl}}(a)$, the nontrivial content
of the asymptotic-order question in~\cite[\S5.3]{jeong2026} is the high-deletion
order of the excess
$f_{\mathrm{pl}}(a) - f_{\mathrm{null}}^{\mathrm{ann}}(a) = \Cunif(1-a)$,
for which~\cite{jeong2026} cited only the $O(a^{4/3}\log(1/a))$ upper bound
of~\cite{drmota2012}.

\emph{Contributions and proof overview.} We prove $\Cunif(1-a) = \Theta(a^3)$
(determining the order of~\eqref{eq:jp_link}) and $R(P_X, W; 1-a) = \Theta_{P_X,W}(a^3)$
for every fixed nondegenerate finite-alphabet i.i.d.\ input $P_X$ and discrete
memoryless channel (DMC) $W$ (with a uniform bound $\Theta((1-2\delta)^4 a^3)$
for $\BSC_\delta \circ \Del_{1-a}$). Whereas~\cite{jeong2026} compares alignment
scores across candidate segmentations, we fix output segment lengths, quantize
source starting points onto a grid of spacing $\hgrid = \lceil\sqrt{\ell}/a\rceil$,
and directly convert shifted coarse-block correlations into per-segment mutual
information via Hoeffding's lemma and the Donsker--Varadhan formula, avoiding
both spin-glass theory and variance bounds. Each grid increment differs from its
deterministic advance by an integer with uniformly bounded first absolute moment,
so its entropy is uniformly bounded by $\ln(8e)$ nats. On the converse side, our
$\chi^2$ collision second-moment bound yields the nonasymptotic bound
$\Ichi^2 a^3/[4(1-a)]$ for arbitrary $(P_X, W)$ and, via one variational
minimization over an auxiliary retention rate, self-containedly recovers
$\Rjp(a) = a^3/4 + O(a^4)$ uniformly over all $\Bern(p)$.

All entropies $\Hnats$, mutual informations $\Inats$, relative entropies $\KL$,
and binary relative entropies $\Dnats(\pi_1\|\pi_0) := \pi_1\ln\frac{\pi_1}{\pi_0}
+ (1-\pi_1)\ln\frac{1-\pi_1}{1-\pi_0}$ are in \emph{nats} ($\ln$), and rates
are in nats per input symbol.

\section{Setup and Main Results}

Let $\mathcal{X}, \mathcal{Y}$ be finite alphabets, $P_X \in \Delta(\mathcal{X})$,
and $W : \mathcal{X} \to \Delta(\mathcal{Y})$ be a DMC with output marginal
$P_Y := P_X W$. Restricting without loss of generality to
$\mathcal{X} = \supp(P_X)$ and $\mathcal{Y} = \supp(P_Y)$ (so $P_Y(y) > 0$ on
$\mathcal{Y}$), write $q := |\mathcal{X}|$ and define the single-letter
$\chi^2$-mutual information
\begin{equation}
  \Ichi := \Ichi(P_X, W)
  := \sum_{x\in\mathcal{X},\, y\in\mathcal{Y}}
     \frac{P_X(x) W(y\mid x)^2}{P_Y(y)} - 1 \ge 0.
\end{equation}
Then $\Ichi > 0 \iff \Inats(X; Y) > 0$, and for $W = \id$,
$\Ichi(P_X, \id) = |\supp(P_X)| - 1$ independently of the weights of $P_X$.

Fix deletion probability $\rho \in (0,1)$ and retention probability
$a := 1-\rho \in (0,1)$. On a common space, draw mutually independent
$X = (X_1, X_2, \dots) \stackrel{\text{i.i.d.}}{\sim} P_X$, retention
indicators $\xi = (\xi_1, \xi_2, \dots) \stackrel{\text{i.i.d.}}{\sim} \Bern(a)$,
and step-wise DMC noise:

\emph{Fixed-input model:} Let $\Yout := (W \circ \Del_\rho)(X^n)$ retain
$t \in [n]$ with $\xi_t = 1$ in order and pass each retained symbol through $W$
(commuting with $\Del_\rho$), with length $L := |\Yout| = \sum_{t=1}^n \xi_t
\sim \Bin(n,a)$ and $I_n := \Inats(X^n; \Yout)$. Splitting
$X^{n_1+n_2} = (X^{(1)}, X^{(2)})$, $\Yout$ is the concatenation of two
independent block outputs, so the data processing inequality (DPI) gives
$I_{n_1+n_2} \le I_{n_1} + I_{n_2}$, as in~\cite[Lemma~II.2]{kanoria2013}; Fekete's
lemma implies that the i.i.d.\ information rate
\begin{equation}
  R(P_X, W; \rho) := \lim_{n\to\infty} \frac{I_n}{n}
  = \inf_{n\ge 1} \frac{I_n}{n} \in [0, \ln|\mathcal{X}|]
  \label{eq:rate_def}
\end{equation}
exists unconditionally. Following~\cite{pernice2024,jeong2026}, we write
$\Cunif(\rho) := R(\Bern(1/2), \id; \rho)$.

\emph{Fixed-output auxiliary model:} Let $1 \le t_1 < t_2 < \dots$ be the
retained indices in $\xi$ ($t_0 := 0$), with i.i.d.\ gaps
$G_j := t_j - t_{j-1} - 1 \sim \Geom(a)$ ($\Prb(G_j = k) = a\rho^k$, $k \ge 0$).
For $m \ge 1$, let $Y^m \in \mathcal{Y}^m$ be the first $m$ retained outputs,
with conditional law
$P_{Y^m\mid X}(y^m) := \E_{\mathbf{t}}[\prod_{j=1}^m W(y_j\mid X_{t_j})]$,
marginal $P_0 := P_Y^{\otimes m}$, and mutual information
$D_m := \Inats(X; Y^m) = \E_X[\KL(P_{Y^m\mid X}\|P_0)] \in [0, m\ln|\mathcal{Y}|]$.

The next lemma equates the fixed-input and fixed-output rates.

\begin{lemma}[Common-Prefix Length Conversion]
\label{lem:prefix}
For every $n, m \ge 1$,
\begin{align}
  &D_m - \E[(m-L)_+]\ln|\mathcal{Y}| \le I_n \nonumber\\
  &\qquad \le D_m + \Hnats(L) + \E[(L-m)_+]\ln|\mathcal{Y}|.
  \label{eq:prefix}
\end{align}
Hence $\lim_{m\to\infty} D_m/m$ exists and $R(P_X, W; 1-a) = a\lim_{m\to\infty} D_m/m$.
\end{lemma}

\begin{IEEEproof}
Under the common coupling, $\Yout = Y^L$, and the Markov chain
$X_{n+1}^\infty - X^n - Y^L$ gives $I_n = \Inats(X; Y^L)$. Expanding
$\Inats(X; Y^m, Y^L)$ two ways gives
$D_m \le I_n + \Inats(X; Y^m \mid Y^L) \le I_n + \Hnats(Y^m \mid Y^L)$ and
$I_n \le D_m + \Inats(X; Y^L \mid Y^m) \le D_m + \Hnats(Y^L \mid Y^m)$.
Since $L = |Y^L|$ is determined by $Y^L$, conditioning on $L$ shows that $Y^m$
is a prefix of $Y^L$ when $L \ge m$ and has $m-L$ unrevealed symbols when
$L < m$, so $\Hnats(Y^m \mid Y^L) \le \E[(m-L)_+]\ln|\mathcal{Y}|$. Likewise,
$\Hnats(Y^L \mid Y^m) \le \Hnats(L) + \Hnats(Y^L \mid Y^m, L)
\le \Hnats(L) + \E[(L-m)_+]\ln|\mathcal{Y}|$, proving~\eqref{eq:prefix}.
Taking $m = \lfloor an \rfloor$ gives $\Hnats(L) \le \ln(n+1)$ and
$\E|L-m| \le 1 + \sqrt{na(1-a)} = o(n)$, so $|I_n/n - D_{\lfloor an\rfloor}/n| \to 0$.
Since $a \in (0,1)$, every integer $m \ge 1$ is hit as $m = \lfloor a\lceil m/a\rceil\rfloor$,
so $D_m/m \to R(P_X, W; 1-a)/a$.
\end{IEEEproof}

Recall the annealed bound of Jeong and Pernice~\cite[Thm.~1.3]{jeong2026}:
\begin{equation}
  \Rjp(a) := -2\hnats(a) - \ln x_{\mathrm{JP}} - a\ln y_{\mathrm{JP}},
  \label{eq:Rjp}
\end{equation}
where $\hnats(a) := -a\ln a - (1-a)\ln(1-a)$,
$x_{\mathrm{JP}} := (\sqrt{9a^2 - 4a + 4} - 3a)/2$, and
$y_{\mathrm{JP}} := (1-x_{\mathrm{JP}})^2 / [2 x_{\mathrm{JP}}(1+x_{\mathrm{JP}})]$.

\begin{theorem}[Cubic High-Deletion Rates for I.I.D.\ Inputs]
\label{thm:main}
Let $(P_X, W)$ be any finite-alphabet pair with $\Inats(X; Y) > 0$ ($\Ichi > 0$).
\begin{enumerate}
  \item[(a)] For \emph{every} pair $f:\mathcal{X}\to\mathbb{R}$,
  $g:\mathcal{Y}\to\mathbb{R}$ with $\E[f(X)] = \E[g(Y)] = 0$,
  $\E[f(X)^2] = \E[g(Y)^2] = 1$, and $\gamma := \E[f(X)g(Y)] > 0$ (such pairs
  always exist), set $K_f := \|f\|_\infty \ge 1$ and
  $\kappa := \gamma/K_f \in (0,1]$. Then for all $a \in (0,1)$,
  \begin{equation}
    \frac{\kappa^4 a^3}{2\times 10^6}
    \le R(P_X, W; 1-a)
    \le \frac{\Ichi^2 a^3}{4(1-a)}.
    \label{eq:thm1a}
  \end{equation}
  Hence every fixed nondegenerate $(P_X, W)$ satisfies
  $R(P_X, W; 1-a) = \Theta_{P_X,W}(a^3)$ as $a \downarrow 0$.
  \item[(b)] For fair binary inputs ($f(x)=g(x)=2x-1$, $\kappa=1$, $\Ichi=1$),
  for all $a \in (0,1)$,
  \begin{equation}
    \frac{a^3}{2\times 10^6}
    \le \Cunif(1-a)
    \le \Rjp(a) < \Rcoll(a),
    \label{eq:thm1b}
  \end{equation}
  where $\Rcoll(a) := a\ln\frac{2(1+(1-a)^2)}{(2-a)^2}$. As $a \downarrow 0$,
  $\Rjp(a) = \frac{a^3}{4} + \frac{a^4}{4} + \frac{3}{32}a^5 + O(a^6)$ and
  $\Rcoll(a) - \Rjp(a) = \frac{a^5}{16} + O(a^6)$. Consequently,
  $\Cunif(1-a) = \Theta(a^3)$ with
  $\frac{1}{2\times 10^6} \le \liminf_{a\downarrow 0} \frac{\Cunif(1-a)}{a^3}
  \le \limsup_{a\downarrow 0} \frac{\Cunif(1-a)}{a^3} \le \frac{1}{4}$.
\end{enumerate}
\end{theorem}

The explicit lower constant $1/(2\times 10^6)$ in~\eqref{eq:thm1a}--\eqref{eq:thm1b}
is unoptimized and intended as a qualitative universal constant.

\begin{corollary}[Biased Binary, Deletion-Substitution, and $q$-ary Channels]
\label{cor:special}
\leavevmode
\begin{enumerate}
  \item[(a)] \emph{All i.i.d.\ binary inputs:} For every $a \in (0,1)$,
  $\sup_{p\in[0,1]} R(\Bern(p), \id; 1-a) \le \Rjp(a)$, while every
  \emph{fixed} $p \in (0,1)$ obeys $R(\Bern(p), \id; 1-a) = \Theta_p(a^3)$
  (improving the $O(a^{4/3}\log(1/a))$ bound of~\cite[Thm.~3]{drmota2012} to
  exact cubic order; fixing $p$ is necessary for the lower bound since
  $p(a) = a^4$ gives rate $\le a\hnats(a^4) = o(a^3)$ even with known mask).
  \item[(b)] \emph{Binary deletion-substitution $\BSC_\delta \circ \Del_{1-a}$:}
  With $\tau_\delta := 1-2\delta \in (0,1]$, uniformly over all
  $a \in (0, 1/2]$ and $\delta \in [0, 1/2)$,
  \begin{equation}
    \frac{\tau_\delta^4 a^3}{2\times 10^6}
    \le R(\Bern(1/2), \BSC_\delta; 1-a)
    \le \frac{1}{2}\,\tau_\delta^4 a^3.
    \label{eq:bsc}
  \end{equation}
  \item[(c)] \emph{$q$-ary deletion channel ($q \ge 2$):}
  $\sup_{P_X\in\Delta([q])} R(P_X, \id; 1-a) \le \frac{(q-1)^2 a^3}{4(1-a)}$,
  every fixed $P_X$ with $|\supp(P_X)| \ge 2$ obeys
  $R(P_X, \id; 1-a) = \Theta_{P_X}(a^3)$, and for $P_X = \Unif([q])$,
  $R(\Unif([q]), \id; 1-a) \ge \frac{a^3}{8\times 10^6}$ for all $a \in (0,1)$.
\end{enumerate}
\end{corollary}

\begin{theorem}[$\chi^2$ Collision Bounds and Variational Recovery of $\Rjp$]
\label{thm:upper}
Generalizing the overlap second-moment bound of~\cite[\S4]{jeong2026}
and~\cite{pernice2024} to arbitrary finite-alphabet $(P_X, W)$:
\begin{enumerate}
  \item[(a)] For any strictly increasing exogenous index law
  $\mathbf{t} = (1 \le t_1 < \dots < t_m)$ independent of $(X, \text{noise})$,
  independent copy $\mathbf{t}'$, and $\Npos(\mathbf{t},\mathbf{t}') :=
  |\{j \in [m] : t_j = t'_j\}|$,
  \begin{align}
    Q_m^{(2)} &:= 1 + \E_X\big[\chi^2(P_{Y^m\mid X} \| P_0)\big] \nonumber\\
              &= \E_{\mathbf{t},\mathbf{t}'}\!\left[(1+\Ichi)^{\Npos(\mathbf{t},\mathbf{t}')}\right].
    \label{eq:chi2id}
  \end{align}
  \item[(b)] Under $\Del_{1-a}$ with $\Ichi > 0$, let $v_\rho := 2\rho/a^2$ and
  \begin{equation}
    \zeta_c(\Ichi, a)
    := \frac{\Ichi^2}{\Ichi^2 + v_\rho + \sqrt{v_\rho^2 + 2\Ichi^2 v_\rho + \Ichi^2}},
    \label{eq:zetac}
  \end{equation}
  which lies in $(0,1)$, increases strictly in $\Ichi > 0$, and equals
  $a^2/[2(1+\rho^2)]$ at $\Ichi = 1$. Then for all $a \in (0,1)$,
  \begin{equation}
    R(P_X, W; 1-a)
    \le -a\ln(1-\zeta_c)
    < \frac{\Ichi^2 a^3}{4(1-a)},
    \label{eq:upper_explicit}
  \end{equation}
  where $\zeta_c := \zeta_c(\Ichi, a)$ and
  $-a\ln(1-\zeta_c) = \frac{\Ichi^2}{4}a^3 + \frac{\Ichi^2}{4}a^4 + O_{\Ichi}(a^5)$.
  At $\Ichi = 1$, $-a\ln(1-\zeta_c(1,a)) = \Rcoll(a) = a\Phi(a)$,
  where $\Phi(a') := \ln(1 + (a')^2/(2-a')^2)$.
  \item[(c)] For any $a, a' \in (0,1)$, let
  $F_a(a') := a\Phi(a') + 2\Dnats(a \| a')$. Applying~\eqref{eq:chi2id} to
  fixed-length uniform $m$-subsets of $[n]$ proves, completely self-containedly,
  \begin{align}
    \sup_{p\in[0,1]} R(\Bern(p), \id; 1-a)
    &\le \inf_{a'\in(0,1)} F_a(a') \nonumber\\
    &= \Rjp(a) < \Rcoll(a),
    \label{eq:variational}
  \end{align}
  where $\Rcoll(a) = F_a(a)$ is the unoptimized point $a' = a$.
\end{enumerate}
\end{theorem}

\section{Proof of the Cubic Lower Bound}
\label{sec:lower}

\emph{Existence of $(f,g)$ and the three scales:} Since $\Inats(X; Y) > 0$,
there exists $(x_0, y_0) \in \mathcal{X} \times \mathcal{Y}$ with
$W(y_0 \mid x_0) > P_Y(y_0)$ (otherwise $W(y\mid x) \le P_Y(y)$ everywhere and
normalization forces equality). The standardized indicators
$f(x) := (\ind[x=x_0]-P_X(x_0))/\sqrt{P_X(x_0)(1-P_X(x_0))}$ and
$g(y) := (\ind[y=y_0]-P_Y(y_0))/\sqrt{P_Y(y_0)(1-P_Y(y_0))}$
satisfy $\E[f]=\E[g]=0$, $\E[f^2]=\E[g^2]=1$, and $\gamma = \E[f(X)g(Y)] > 0$.
Fix any valid $(f,g)$; Cauchy--Schwarz and $1 = \E[f^2] \le K_f^2$ give
$K_f \ge 1$ and $\kappa = \gamma/K_f \in (0,1]$.

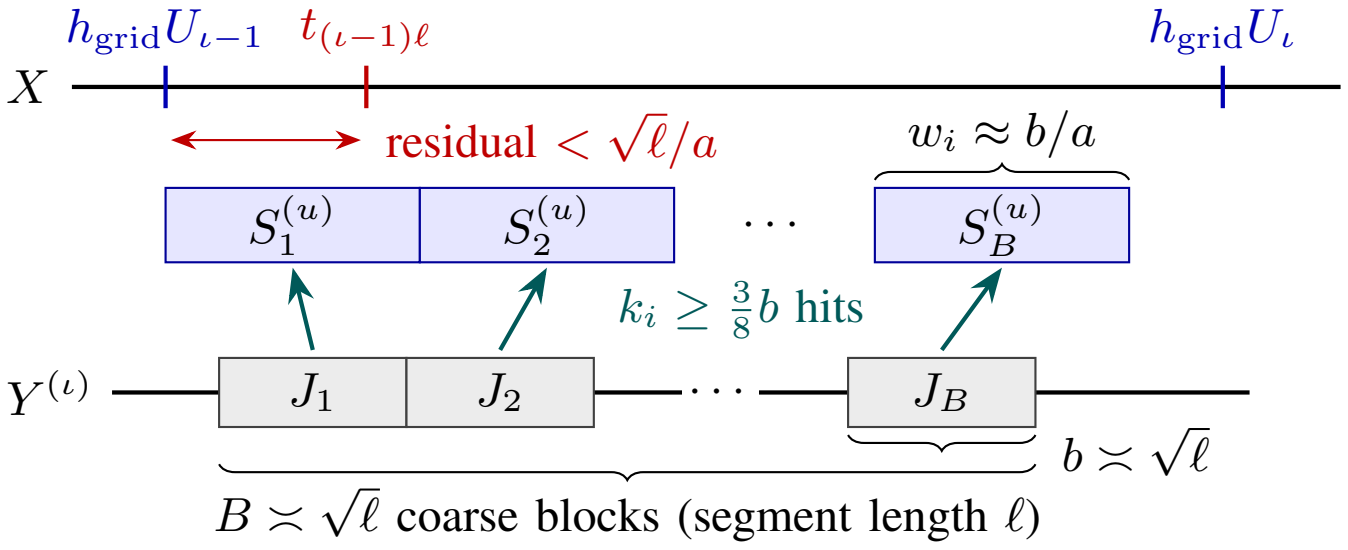
\begin{figure}[!t]
\centering
\begin{tikzpicture}[x=0.01\columnwidth, y=1pt, >=Stealth, font=\small,
    every node/.style={inner sep=1pt},
    win/.style={fill=blue!10, draw=blue!60!black},
    blk/.style={fill=gray!15, draw=black!75},
    map/.style={->, thick, teal!70!black},
    br/.style={decorate, decoration={brace, amplitude=3pt}}]
  \node[anchor=west, inner sep=0pt] at (0,86) {$X$};
  \draw[thick] (5,86) -- (99.8,86);
  \draw[thick, blue!70!black] (12,82) -- (12,90);
  \node[blue!70!black, anchor=south] at (12,91) {$\hgrid U_{\iota-1}$};
  \draw[thick, red!75!black] (27,82) -- (27,90);
  \node[red!75!black, anchor=south] at (27,91) {$t_{(\iota-1)\ell}$};
  \draw[thick, blue!70!black] (91,82) -- (91,90);
  \node[blue!70!black, anchor=south] at (91,91) {$\hgrid U_{\iota}$};
  \draw[<->, red!75!black] (12.4,76) -- (26.6,76);
  \node[red!75!black, anchor=west] at (28,76) {residual $<\sqrt{\ell}/a$};
  \draw[win] (12,53) rectangle (31,67);   \node at (21.5,60) {$S_1^{(u)}$};
  \draw[win] (31,53) rectangle (50,67);   \node at (40.5,60) {$S_2^{(u)}$};
  \node at (57.5,60) {$\cdots$};
  \draw[win] (65,53) rectangle (84,67);   \node at (74.5,60) {$S_B^{(u)}$};
  \draw[br] (65,68.5) -- (84,68.5) node[midway, above=3pt] {$w_i \approx b/a$};
  \draw[map] (23,36.5) -- (21.5,52);
  \draw[map] (37,36.5) -- (40.5,52);
  \draw[map] (70,36.5) -- (74.5,52);
  \node[teal!70!black] at (55,44) {$k_i \ge \tfrac{3}{8}b$ hits};
  \node[anchor=west, inner sep=0pt] at (0,28.5) {$Y^{(\iota)}$};
  \draw[thick] (8,28.5) -- (93,28.5);
  \draw[blk] (16,22) rectangle (30,35);   \node at (23,28.5) {$J_1$};
  \draw[blk] (30,22) rectangle (44,35);   \node at (37,28.5) {$J_2$};
  \node[fill=white] at (53.5,28.5) {$\cdots$};
  \draw[blk] (63,22) rectangle (77,35);   \node at (70,28.5) {$J_B$};
  \draw[br] (77,20.5) -- (63,20.5);
  \node[anchor=west] at (78.5,17.5) {$b \asymp \sqrt{\ell}$};
  \draw[br] (77,15) -- (16,15)
    node[midway, below=3pt] {$B \asymp \sqrt{\ell}$ coarse blocks (segment length $\ell$)};
\end{tikzpicture}\par
\vspace{-4pt}
\caption{Quantized starting grid $\hgrid U_{\iota-1}$ ($\hgrid = \lceil\sqrt{\ell}/a\rceil$) and
shifted source windows $S_i^{(u)}$ aligned to output blocks $J_i$ of $Y^{(\iota)}$.
On good masks, the combined grid residual and drift ($<4\sqrt{\ell}/a$) keep
$k_i \ge \frac{3}{8}b$ indices of $J_i$ inside $S_i^{(u)}$.}
\label{fig:grid}
\end{figure}

Before giving the details, we highlight the three scales that determine the
exponent $3$. Partitioning the retained output $Y^{r\ell}$ into $r$ segments
$Y^{(\iota)} := Y_{((\iota-1)\ell+1):\iota\ell}$ of length $\ell$ (with source
spans $N_\iota := t_{\iota\ell} - t_{(\iota-1)\ell}$), each segment is
subdivided into $B \asymp \sqrt{\ell}$ coarse blocks of width
$b \asymp \sqrt{\ell}$, aligned with disjoint source windows of width
$w_i \asymp b/a$ anchored at a quantized starting grid of spacing
$\hgrid := \lceil\sqrt{\ell}/a\rceil$ (see Fig.~\ref{fig:grid}). On good masks,
the coarse-block inner product $T^{(u)}$ has mean $\Omega(\gamma B\sqrt{a})$,
while under the product null law Hoeffding's lemma yields a sub-Gaussian MGF
with variance proxy $K_f^2 V$ ($\E[V] = B$). The Donsker--Varadhan formula
therefore converts this directly into $\Omega(\kappa^2 B a) = \Omega(\kappa^2 a\sqrt{\ell})$
nats of mutual information per segment. Choosing $\ell \asymp \kappa^{-4} a^{-2}$
makes this gain exceed the $O(1)$ quantized-grid boundary entropy per segment,
so each segment retains $\Omega(1)$ nats. Since a segment spans
$\ell/a \asymp \kappa^{-4} a^{-3}$ input symbols on average, the rate is
$\Omega(\kappa^4 a^3)$.

Formally, define $U_\iota := \lfloor t_{\iota\ell}/\hgrid \rfloor \in \mathbb{Z}_{\ge 0}$
($\iota = 0,\dots,r$, $U_0 = 0$) and $\mathbf{U} := (U_0, \dots, U_{r-1})$.

\begin{lemma}[Shifted Local Coarse-Block Bound via Donsker--Varadhan]
\label{lem:local}
Let $a \in (0,1)$, $\ell \ge 1$, $b := \lceil 16\sqrt{\ell} + 4 \rceil$, and
$B := \lfloor \ell/b \rfloor \ge 1$. For every $\iota \in [r]$ and every
$u \in \mathbb{Z}_{\ge 0}$ with $\Prb(U_{\iota-1} = u) > 0$,
\begin{equation}
  \Inats\big(X;\, Y^{(\iota)} \mid U_{\iota-1} = u\big)
  > \frac{2}{45}\,\kappa^2 B a.
  \label{eq:local}
\end{equation}
\end{lemma}

\begin{IEEEproof}
Fix $\iota \in [r]$ and $u \in \mathbb{Z}_{\ge 0}$ with $\Prb(U_{\iota-1}=u) > 0$.

\emph{1. Shifted windows and mask concentration:} For $i \in [B]$, set
$J_i := \{(i-1)b+1, \dots, ib\}$ and
$S_i^{(u)} := \{\hgrid u + \lfloor (i-1)b/a \rfloor + 1, \dots,
\hgrid u + \lfloor ib/a \rfloor\}$ of width $w_i := |S_i^{(u)}|$. Since
$\hgrid u \ge 0$, every element of $S_i^{(u)}$ is positive; because
$\frac{b}{a}-1 < w_i < \frac{b}{a}+1$ and $b \ge 20 \Rightarrow 1 < \frac{b}{4a}$,
\begin{equation}
  \frac{3}{4}\frac{b}{a} < w_i < \frac{5}{4}\frac{b}{a},
  \qquad w_i \ge b \ge 20 \qquad (\forall i \in [B]),
  \label{eq:widths}
\end{equation}
so $S_1^{(u)}, \dots, S_B^{(u)}$ are consecutive nonempty (hence pairwise
disjoint) integer intervals.

Given $U_{\iota-1} = u$, the grid residual satisfies
$0 \le t_{(\iota-1)\ell} - \hgrid u \le \hgrid - 1 < \sqrt{\ell}/a$. Since
$U_{\iota-1}$ depends only on past gaps $G_1, \dots, G_{(\iota-1)\ell}$, the
future gaps $G_{(\iota-1)\ell+1}, \dots, G_{\iota\ell}$ remain i.i.d.\ and
independent of $U_{\iota-1}$. Let
$\Delta_j^{(\iota)} := t_{(\iota-1)\ell+j} - t_{(\iota-1)\ell} - j/a$
($j \in [\ell]$), which has mean $0$ and
$\Var(\Delta_\ell^{(\iota)}) = \ell(1-a)/a^2 < \ell/a^2$. For $\Emask^{(\iota)} := \{\max_{1\le j\le \ell} |\Delta_j^{(\iota)}| < 3\sqrt{\ell}/a\}$,
Kolmogorov's maximal inequality gives
$\Prb((\Emask^{(\iota)})^c \mid U_{\iota-1} = u) \le \frac{\ell(1-a)/a^2}{9\ell/a^2} < \frac{1}{9}$.
On $\Emask^{(\iota)} \cap \{U_{\iota-1}=u\}$, the total offset from
$\hgrid u + j/a$ is strictly less than
$\frac{4\sqrt{\ell}}{a} < \frac{4\sqrt{\ell} + 1 - a}{a} \le \frac{b}{4a} - 1$.
Hence every integer $j \in J_i$ with
$(i-1)b + \frac{b}{4} \le j \le ib - \frac{b}{4}$ maps strictly into
$S_i^{(u)}$; checking $b \bmod 4$ gives, for all $b \ge 4$,
\begin{align}
  k_i(\mathbf{t})
  &:= \big|\{j \in J_i : t_{(\iota-1)\ell+j} \in S_i^{(u)}\}\big| \nonumber\\
  &\ge \lfloor 3b/4 \rfloor - \lceil b/4 \rceil + 1
   \ge (b-1)/2 \ge 3b/8.
  \label{eq:hits}
\end{align}

\emph{2. Local statistic and Hoeffding MGF under the product law:} Let
$S^{(u)} := \bigcup_{i=1}^B S_i^{(u)}$ (a finite set of source indices) and
$X_{S^{(u)}} := (X_t)_{t\in S^{(u)}}$. Because $U_{\iota-1}$ depends only on
$\xi \perp (X, \text{noise})$, conditioning on $U_{\iota-1}=u$ leaves
$X_{S^{(u)}} \sim P_X^{\otimes |S^{(u)}|}$ and (by strict monotonicity of
$\mathbf{t}$) $Y^{(\iota)} \sim P_Y^{\otimes\ell}$ independently of $\mathbf{t}$.
By DPI, $\Inats(X; Y^{(\iota)} \mid U_{\iota-1}=u) \ge \KL(P_1^{(u)} \| P_0^{(u)})$,
where $P_1^{(u)} := \mathrm{Law}(X_{S^{(u)}}, Y^{(\iota)} \mid U_{\iota-1}=u)$
and $P_0^{(u)} := P_X^{\otimes |S^{(u)}|} \otimes P_Y^{\otimes\ell}$ live on
the finite set $\mathcal{X}^{|S^{(u)}|} \times \mathcal{Y}^\ell$ with strictly
positive $P_0^{(u)}$. Define
\begin{equation*}
  \alpha_i := \frac{1}{\sqrt{b}}\sum_{j\in J_i} g\big(Y_{(\iota-1)\ell+j}\big), \quad
  \beta_i^{(u)} := \frac{1}{\sqrt{w_i}}\sum_{t\in S_i^{(u)}} f(X_t),
\end{equation*}
$T^{(u)} := \sum_{i=1}^B \alpha_i \beta_i^{(u)}$, and
$V := \sum_{i=1}^B \alpha_i^2$.
Under $P_0^{(u)}$, fix any $Y^{(\iota)}$. Since $f(X_t) \in [-K_f, K_f]$ has
mean zero, Hoeffding's lemma gives
$\E[e^{\lambda_0 f(X_t)}] \le e^{K_f^2 \lambda_0^2 / 2}$ for all
$\lambda_0 \in \mathbb{R}$. By disjointness of $S_1^{(u)}, \dots, S_B^{(u)}$
and independence of $X_t$,
$\E_{P_0^{(u)}}[e^{\lambda T^{(u)}} \mid Y^{(\iota)}] \le \exp(\tfrac{1}{2}\lambda^2 K_f^2 V)$
for all $\lambda \in \mathbb{R}$. Setting $\phi_\lambda := \lambda T^{(u)} - \tfrac{1}{2}\lambda^2 K_f^2 V$ and
averaging over $Y^{(\iota)}$ yields
$\E_{P_0^{(u)}}[e^{\phi_\lambda}]
= \E_{Y^{(\iota)}}[\exp(-\tfrac{1}{2}\lambda^2 K_f^2 V)\,
  \E_{P_0^{(u)}}[e^{\lambda T^{(u)}} \mid Y^{(\iota)}]] \le 1$.

\emph{3. Donsker--Varadhan variational bound:} Under $P_1^{(u)}$,
$Y^{(\iota)} \sim P_Y^{\otimes\ell}$ gives $\E_{P_1^{(u)}}[V] = B$. Moreover,
for \emph{every} mask $\mathbf{t}$, memorylessness gives
$\E[T^{(u)} \mid \mathbf{t}] = \sum_{i=1}^B \frac{k_i(\mathbf{t})\gamma}{\sqrt{b w_i}} \ge 0$
(since $k_i(\mathbf{t}) \ge 0$ and $\gamma > 0$). Restricting to $\Emask^{(\iota)}$ (which has conditional probability $>8/9$)
and substituting~\eqref{eq:widths} and~\eqref{eq:hits} yields
$\E_{P_1^{(u)}}[T^{(u)}] > \frac{8}{9}\cdot\frac{3}{8}\sqrt{\frac{4}{5}}\,\gamma B\sqrt{a}
= \frac{2}{3\sqrt{5}}\gamma B\sqrt{a}$.
By the Donsker--Varadhan inequality (Jensen's inequality on
$\E_{P_1^{(u)}}[\ln(e^{\phi_\lambda} P_0^{(u)}/P_1^{(u)})]$) and
$\E_{P_0^{(u)}}[e^{\phi_\lambda}] \le 1$, for every $\lambda > 0$,
\begin{align*}
  \KL(P_1^{(u)} \| P_0^{(u)})
  &\ge \E_{P_1^{(u)}}[\phi_\lambda] - \ln \E_{P_0^{(u)}}[e^{\phi_\lambda}] \\
  &\ge \lambda \E_{P_1^{(u)}}[T^{(u)}] - \frac{\lambda^2 K_f^2}{2} B.
\end{align*}
Optimizing $\lambda = \E_{P_1^{(u)}}[T^{(u)}]/(K_f^2 B)$ yields
$\Inats(X; Y^{(\iota)} \mid U_{\iota-1}=u) \ge
\frac{(\E_{P_1^{(u)}}[T^{(u)}])^2}{2 K_f^2 B} > \frac{2}{45}\kappa^2 B a$.
\end{IEEEproof}

Revealing exact source spans $N_1,\dots,N_r$ across $r$ segments would incur
entropy $\Theta(\ln(e\ell/a))$ per segment and lose a logarithmic factor
$\ln(e/a)$. The quantized starting grid $\mathbf{U}$ eliminates this logarithmic
loss completely.

\begin{lemma}[Quantized-Grid Entropy and Accumulation]
\label{lem:grid}
For all $a \in (0,1)$ and integers $\ell, r \ge 1$,
\begin{align}
  \Hnats(\mathbf{U}) &\le (r-1)\ln(8e), \label{eq:gridH}\\
  D_{r\ell} &\ge \sum_{\iota=1}^r \Inats\big(X;\, Y^{(\iota)} \mid U_{\iota-1}\big)
    - \Hnats(\mathbf{U}). \label{eq:gridacc}
\end{align}
\end{lemma}

\begin{IEEEproof}
For $\iota \in [r-1]$, define the centered grid increments
$M_\iota := U_\iota - U_{\iota-1} - \lfloor \ell/(a\hgrid) \rfloor$. Writing
$t_{\iota\ell} = \hgrid U_\iota + \nu_\iota$ and
$\ell/a = \hgrid \lfloor \ell/(a\hgrid) \rfloor + \nu_*$ with
$\nu_\iota, \nu_* \in [0, \hgrid)$, we obtain
$N_\iota - \ell/a = \hgrid M_\iota + (\nu_\iota - \nu_{\iota-1} - \nu_*)$.
Since $-2\hgrid < \nu_\iota - \nu_{\iota-1} - \nu_* < \hgrid$,
$|M_\iota| \le |N_\iota - \ell/a|/\hgrid + 2$. Because
$N_\iota \sim \ell + \NegBin(\ell, a)$ has mean $\ell/a$ and variance
$\ell(1-a)/a^2 < \ell/a^2 \le \hgrid^2$, Cauchy--Schwarz gives
$\E|M_\iota| \le \sqrt{\Var(N_\iota)}/\hgrid + 2 < 3$. Nonnegativity of KL
divergence to a geometric law of mean $\E|M_\iota|$ bounds
$\Hnats(|M_\iota|) \le \ln(e(\E|M_\iota|+1)) \le \ln(4e)$; adding one sign bit
yields $\Hnats(M_\iota) \le \ln(8e)$. Since $U_0 = 0$ and $(M_1,\dots,M_{r-1})$
determines $\mathbf{U}$, subadditivity of discrete entropy gives~\eqref{eq:gridH}.

For~\eqref{eq:gridacc}, since $\mathbf{U} \perp X$ is discrete, the chain rule
and conditioning-reduces-entropy give (allowing shifted test windows to overlap
across segments)
\begin{align*}
  &\Hnats(Y^{r\ell} \mid X)
  \le \Hnats(Y^{r\ell}, \mathbf{U} \mid X) \\
  &\quad= \Hnats(\mathbf{U})
     + \sum_{\iota=1}^r \Hnats\big(Y^{(\iota)} \mid X, \mathbf{U}, Y^{(<\iota)}\big) \\
  &\quad\le \Hnats(\mathbf{U})
     + \sum_{\iota=1}^r \Hnats\big(Y^{(\iota)} \mid X, U_{\iota-1}\big),
\end{align*}
where $Y^{(<\iota)} := (Y^{(1)},\dots,Y^{(\iota-1)})$. Since
$Y^{r\ell} \sim P_Y^{\otimes r\ell}$ and $Y^{(\iota)} \perp \mathbf{t}$
implies $Y^{(\iota)} \perp U_{\iota-1}$,
$\Hnats(Y^{r\ell}) = \sum_{\iota=1}^r \Hnats(Y^{(\iota)} \mid U_{\iota-1})$.
Subtracting yields~\eqref{eq:gridacc}.
\end{IEEEproof}

\begin{IEEEproof}[Proof of Theorem~\ref{thm:main} (Lower Bound)]
Set $K_0 := 2500$ and $\ell := \lceil (K_0/(\kappa^2 a))^2 \rceil$. Since $\kappa \in (0,1]$ and $a \in (0,1)$, $\ell \ge K_0^2$ so
$\sqrt{\ell} \ge 2500$, giving
$b = \lceil 16\sqrt{\ell} + 4 \rceil < 16.01\sqrt{\ell}$ and
$B = \lfloor \ell/b \rfloor > \sqrt{\ell}/16.01 - 1 > \sqrt{\ell}/17 \ge 1$.
Averaging~\eqref{eq:local} over $U_{\iota-1}$ and substituting
into~\eqref{eq:gridH}--\eqref{eq:gridacc}, each segment nets at least
$\frac{2}{45}\kappa^2 B a - \ln(8e) > \frac{1000}{153} - \ln(8e) > 3.4$ nats,
so $D_{r\ell} > 3.4\, r$ for all $r \ge 1$. By Lemma~\ref{lem:prefix} and
prefix monotonicity ($D_m \ge D_{\lfloor m/\ell\rfloor\ell}$),
$R(P_X, W; 1-a) = a\lim_{m\to\infty} D_m/m \ge 3.4\, a/\ell$. Since
$\ell < (K_0^2 + 1)/(\kappa^4 a^2) = 6{,}250{,}001/(\kappa^4 a^2)$ (as
$\kappa^4 a^2 < 1$), we obtain
$R(P_X, W; 1-a) > \frac{3.4}{6{,}250{,}001}\kappa^4 a^3 > \frac{\kappa^4 a^3}{2\times 10^6}$.
Taking $P_X = \Bern(1/2)$, $W = \id$, and $f=g=2x-1$ ($\kappa = 1$) gives
Theorem~\ref{thm:main}(b)'s lower bound.
\end{IEEEproof}

\section{Proof of Upper Bounds and Corollaries}
\label{sec:upper}

\begin{IEEEproof}[Proof of Theorem~\ref{thm:upper}]
\emph{Part (a):} Expanding $Q_m^{(2)} = \E_X[\sum_{y^m} P_{Y^m\mid X}(y^m)^2/P_0(y^m)]$
and applying Tonelli's theorem gives
$Q_m^{(2)} = \E_{\mathbf{t},\mathbf{t}'}[\E_{X, Y^m\sim P_0}[\Pi_m]]$, where
$\Pi_j := \prod_{s=1}^j \frac{W(Y_s\mid X_{t_s}) W(Y_s\mid X_{t'_s})}{P_Y(Y_s)^2}$.
Fix strictly increasing $(\mathbf{t}, \mathbf{t}')$ and induct backward from
$j = m$ to $1$. For $t_{\max} := \max(t_j, t'_j)$, $\Pi_{j-1}$ does not depend
on $X_{t_{\max}}$ or $Y_j$. If $t_j = t'_j$, averaging over independent
$(X_{t_j}, Y_j)$ gives $\sum_{x,y} P_X(x) W(y\mid x)^2/P_Y(y) = 1 + \Ichi$, so
$\E[\Pi_j] = (1+\Ichi)\E[\Pi_{j-1}]$. If $t_j \neq t'_j$ (say
$t_j = t_{\max} > t'_j$), averaging over $X_{t_j} \sim P_X$ cancels the first
factor to $1$, and averaging over $Y_j \sim P_Y$ gives
$\sum_y W(y\mid X_{t'_j}) = 1$, so $\E[\Pi_j] = \E[\Pi_{j-1}]$. Induction
yields~\eqref{eq:chi2id}.

\emph{Part (b):} Under $\Del_{1-a}$, let $Z_j := \sum_{s=1}^j (G_s - G'_s)$
($Z_0 := 0$) have i.i.d.\ return times $\sigma_1, \sigma_2, \dots \in
\mathbb{Z}_{\ge 1}\cup\{\infty\}$ and $\psi(\zeta) := \E[(1-\zeta)^{\sigma_1}]$
($\zeta \in (0,1)$, $(1-\zeta)^\infty := 0$). Markov's inequality gives
$\Prb(\Npos \ge s) = \Prb(\sum_{\iota=1}^s \sigma_\iota \le m) \le (1-\zeta)^{-m}\psi(\zeta)^s$.
The Green's function $\mathcal{G}(1-\zeta) := \sum_{j=0}^\infty (1-\zeta)^j \Prb(Z_j=0)$
obeys $\psi(\zeta) = (\mathcal{G}(1-\zeta)-1)/\mathcal{G}(1-\zeta)$. Since
$|\phi_G(\omega)|^2 = [1 + v_\rho(1-\cos\omega)]^{-1}$, Fourier inversion and
monotone convergence give
\begin{align*}
  \mathcal{G}(1-\zeta)
  &= \frac{1}{2\pi}\int_{-\pi}^{\pi} \frac{d\omega}{1 - (1-\zeta)|\phi_G(\omega)|^2} \\
  &= 1 + \frac{1-\zeta}{2\pi}\int_{-\pi}^{\pi} \frac{d\omega}{(\zeta+v_\rho) - v_\rho\cos\omega} \\
  &= 1 + \frac{1-\zeta}{\sqrt{\zeta(\zeta + 2v_\rho)}}.
\end{align*}
Set $\eta(\zeta) := \Ichi(\mathcal{G}(1-\zeta)-1) = \frac{\Ichi(1-\zeta)}{\sqrt{\zeta(\zeta+2v_\rho)}}$.
Since $\eta$ decreases strictly in $\zeta \in (0,1)$ and increases strictly in
$\Ichi > 0$, $\eta(\zeta) = 1$ has unique root $\zeta_c(\Ichi, a) \in (0,1)$
given by~\eqref{eq:zetac}, strictly increasing in $\Ichi$. For any fixed
$\zeta \in (\zeta_c, 1)$, $\eta(\zeta) < 1 \iff (1+\Ichi)\psi(\zeta) < 1$ and
$\frac{\Ichi\psi(\zeta)}{1-(1+\Ichi)\psi(\zeta)} = \frac{\eta(\zeta)}{1-\eta(\zeta)}$.
Summing $(1+\Ichi)^{\Npos} = 1 + \Ichi\sum_{s=1}^\infty (1+\Ichi)^{s-1}\ind[\Npos \ge s]$
gives
\begin{align}
  Q_m^{(2)} &\le 1 + (1-\zeta)^{-m}\frac{\eta(\zeta)}{1-\eta(\zeta)} \nonumber\\
            &\le \left(1 + \frac{\eta(\zeta)}{1-\eta(\zeta)}\right)(1-\zeta)^{-m}.
  \label{eq:Qfree}
\end{align}
By Jensen's inequality $D_m \le \ln Q_m^{(2)}$; letting $m \to \infty$ and
$\zeta \downarrow \zeta_c$, Lemma~\ref{lem:prefix} gives
$R(P_X, W; 1-a) = a\lim_{m\to\infty} D_m/m \le -a\ln(1-\zeta_c(\Ichi, a))$.
Moreover, the root equation $\Ichi^2(1-\zeta_c)^2 = \zeta_c(\zeta_c + 2v_\rho)
> 2v_\rho \zeta_c$ implies $\frac{\zeta_c}{1-\zeta_c} < \frac{\Ichi^2(1-\zeta_c)}{2v_\rho}
< \frac{\Ichi^2}{2v_\rho} = \frac{\Ichi^2 a^2}{4(1-a)}$; using
$-\ln(1-z) \le z/(1-z)$ yields~\eqref{eq:upper_explicit} for all $a \in (0,1)$.
Substituting $v_\rho = 2(1-a)/a^2$ in~\eqref{eq:zetac} gives
$\zeta_c = \frac{\Ichi^2}{4}a^2 + \frac{\Ichi^2}{4}a^3 + O_{\Ichi}(a^4)$.

\emph{Part (c) and self-contained variational recovery of $\Rjp(a)$:} For
$W = \id$ and any $p \in (0,1)$ ($p \in \{0,1\}$ have rate $0$), $L \perp X^n$
gives $I_n = \sum_{m=0}^n \Prb(L=m)\Inats(X^n; \Yout \mid L=m)$. Given $L=m$,
$\mathbf{t}$ is a uniform $m$-subset of $[n]$ independent of $X^n$, and
$\Ichi(\Bern(p), \id) = 1$. By~\eqref{eq:chi2id} and Jensen,
$\Inats(X^n; \Yout \mid L=m) \le \ln Q_{n,m}$, where
$Q_{n,m} := \E_{\mathbf{t},\mathbf{t}'}[2^{\Npos(\mathbf{t},\mathbf{t}')}]
= \binom{n}{m}^{-2}\sum_{\mathbf{t},\mathbf{t}'} 2^{\Npos(\mathbf{t},\mathbf{t}')}$
is independent of $p$ (matching the normalized second moment
of~\cite[Eq.~(4.1)]{jeong2026}). Uniformly subsampling $m$ coordinates from a
uniform $m'$-subsequence ($m \le m'$) gives a uniform $m$-subsequence, so DPI
makes $\Inats(X^n; \Yout \mid L=m)$ nondecreasing in $m$. For any $\varepsilon \in (0, 1-a)$ and $m_\varepsilon := \lfloor (a+\varepsilon)n \rfloor < n$,
$I_n/n \le \frac{1}{n}\ln Q_{n, m_\varepsilon} + (\ln 2)\Prb(L > m_\varepsilon)$.

We now bound $\limsup_{n\to\infty}\frac{1}{n}\ln Q_{n, \lfloor\tilde{a}n\rfloor}$
directly from~\eqref{eq:Qfree}. Fix $\tilde{a}, a' \in (0,1)$ and draw two
independent free retention masks at rate $a'$. One mask retains exactly $m$ of
the first $n$ bits with probability $p_{n,m}(a') := \binom{n}{m}(a')^m(1-a')^{n-m}$;
given that both do, their first $m$ retained positions are independent uniform
$m$-subsets of $[n]$. By nonnegativity,
$p_{n,m}(a')^2 Q_{n,m} \le Q_m^{\mathrm{free}}(a')$. Taking
$m = \lfloor\tilde{a}n\rfloor$ and $\frac{1}{n}\ln(\cdot)$ as $n \to \infty$,
Stirling's formula and~\eqref{eq:Qfree} yield
$\limsup_{n\to\infty} \frac{1}{n}\ln Q_{n,\lfloor\tilde{a}n\rfloor} \le F_{\tilde{a}}(a')$.
Substituting $x := (1-a')^2 \in (0,1)$ (so $(1-\sqrt{x})^2(1+\sqrt{x})^2 = (1-x)^2$)
rewrites $F_{\tilde{a}}(a')$ identically for every $x \in (0,1)$ as
\begin{equation*}
  F_{\tilde{a}}(a')
  = -2\hnats(\tilde{a}) - \ln x
    - \tilde{a}\ln\frac{(1-x)^2}{2x(1+x)}.
\end{equation*}
Differentiating in $x$ gives
$\frac{dF_{\tilde{a}}}{dx} = \frac{x^2 + 3\tilde{a}x - (1-\tilde{a})}{x(1-x^2)}$,
which vanishes uniquely at $x = x_{\mathrm{JP}}(\tilde{a})$ (negative below,
positive above). Substituting $x_{\mathrm{JP}}$ directly recovers
$\inf_{a'\in(0,1)} F_{\tilde{a}}(a') = \Rjp(\tilde{a})$ in~\eqref{eq:Rjp};
by~\cite[Thm.~1.3]{jeong2026}, $\Rjp(\tilde{a})$ is the exact annealed exponent
of $Q_{n,\lfloor\tilde{a}n\rfloor}$, so tilting to
$a'_* := 1-\sqrt{x_{\mathrm{JP}}(\tilde{a})} = \tilde{a} - \frac{1}{4}\tilde{a}^3 + O(\tilde{a}^4)$
is exponentially tight. Moreover, at $a' = \tilde{a}$ we have $x = (1-\tilde{a})^2$, where
$x^2 + 3\tilde{a}x - (1-\tilde{a}) = -(1-\tilde{a})\tilde{a}^3 < 0$, so
$\Rjp(\tilde{a}) = \inf_{a'} F_{\tilde{a}}(a') < F_{\tilde{a}}(\tilde{a}) = \Rcoll(\tilde{a})$
strictly for all $\tilde{a} \in (0,1)$. Letting $n \to \infty$ and then
$\varepsilon \downarrow 0$ by continuity of $\Rjp$ proves~\eqref{eq:variational}.

Finally, differentiating~\eqref{eq:Rjp} using $x_{\mathrm{JP}}^2 + 3ax_{\mathrm{JP}} = 1-a$
gives $\Rjp'(a) = \ln\frac{2(1+x_{\mathrm{JP}})^3}{x_{\mathrm{JP}}(x_{\mathrm{JP}}+3)^2}$.
Inserting $x_{\mathrm{JP}} = 1 - 2a + a^2 + \frac{1}{2}a^3 - \frac{1}{4}a^4 + O(a^5)$
yields $\Rjp'(a) = \frac{3}{4}a^2 + a^3 + \frac{15}{32}a^4 + O(a^5)$, which
integrates from $\Rjp(0^+)=0$ to
$\Rjp(a) = \frac{a^3}{4} + \frac{a^4}{4} + \frac{3}{32}a^5 + O(a^6)$; comparing
with $\Rcoll(a) = \frac{a^3}{4} + \frac{a^4}{4} + \frac{5}{32}a^5 + O(a^6)$
gives $\Rcoll(a) - \Rjp(a) = \frac{a^5}{16} + O(a^6)$.
\end{IEEEproof}

\begin{IEEEproof}[Proof of Corollary~\ref{cor:special}]
Part~(a) follows from Theorem~\ref{thm:main}(a) and Theorem~\ref{thm:upper}(c).
For Part~(b), $\Ichi(\Bern(1/2),\BSC_\delta) = \tau_\delta^2$, and
$f(x)=g(x)=2x-1$ gives $\kappa = \tau_\delta$; substituting into~\eqref{eq:thm1a}
yields~\eqref{eq:bsc} for all $a \in (0, 1/2]$ (as $\frac{1}{4(1-a)} \le \frac{1}{2}$).
For Part~(c), $\Ichi(P_X,\id) = |\supp(P_X)|-1 \le q-1$ in~\eqref{eq:thm1a}
gives the upper bound. For $P_X = \Unif([q])$, partition $[q]$ into
$\mathcal{X}_1, \mathcal{X}_2$ of sizes $q_1 := \lfloor q/2 \rfloor$ and
$q_2 := \lceil q/2 \rceil$, and set $f=g=\sqrt{q_2/q_1}$ on $\mathcal{X}_1$ and
$-\sqrt{q_1/q_2}$ on $\mathcal{X}_2$; then $\gamma = 1$,
$K_f = \sqrt{q_2/q_1} \le \sqrt{2}$, $\kappa \ge 1/\sqrt{2}$, and~\eqref{eq:thm1a}
yields $\frac{a^3}{8\times 10^6}$.
\end{IEEEproof}

\section{Discussion and Open Problems}

\begin{enumerate}
  \item \emph{Exact cubic constant:} By Theorem~\ref{thm:main}(b), all limit
  points of $\Cunif(1-a)/a^3$ lie in $[\frac{1}{2\times 10^6}, \frac{1}{4}]$.
  Does $\lim_{a\downarrow 0} \Cunif(1-a)/a^3$ exist, and is it strictly below
  $1/4$?
  \item \emph{Large-alphabet $q$-ary transition:} Fixed $q$ gives $\Theta_q(a^3)$
  (lower bound independent of $q$; upper bound $\sim (q-1)^2 a^3/4$), while
  revealing the mask gives $a\ln q$ at cost $\le \hnats(a) \le a\ln(e/a)$
  (cf.~\cite{tavakoli2026}), so $q \ge a^{-1-\epsilon}$ ($\epsilon>0$ fixed)
  achieves $\Theta_\epsilon(a\ln q)$. What is the scaling on $1 \ll q \ll a^{-1}$,
  and can multidimensional tests along all singular directions match $\Ichi^2$?
  \item \emph{I.I.D.-to-Markov transition:} Memoryless inputs yield
  $\Theta(a^3)$, while correlated run-length/Markov inputs achieve
  $\Theta(a)$~\cite{mitzenmacher2006,kirsch2010}. For symmetric first-order
  Markov inputs ($p_{\mathrm{tr}} \in (0, 1/2]$), how does the rate interpolate over
  $p_{\mathrm{tr}} \asymp a^{\beta_0}$, $\beta_0 \in (0, 1]$?
\end{enumerate}

\IEEEtriggeratref{11}
\bibliographystyle{IEEEtran}
\bibliography{refs}

\end{document}